\documentclass[letterpaper,twocolumn,10pt]{article}
\usepackage{iftex}
\ifXeTeX
  \expandafter\def\csname ver@breakurl.sty\endcsname{}
  \expandafter\def\csname opt@breakurl.sty\endcsname{}
  \usepackage{microtype}
  \expandafter\def\csname opt@microtype.sty\endcsname{kerning,spacing}
\fi
\usepackage{usenix}

\usepackage{xurl}
\ifXeTeX
  \usepackage[no-math]{fontspec}
  \defaultfontfeatures{Extension=.otf, UprightFont=*-regular, BoldFont=*-bold, ItalicFont=*-italic, BoldItalicFont=*-bolditalic}
\fi
\usepackage{amssymb}
\usepackage{booktabs, array, makecell}
\usepackage[export]{adjustbox}
\usepackage{graphicx}
\usepackage{caption}

\renewcommand{\abstractname}{Abstract}

\newcolumntype{L}[1]{>{\raggedright\arraybackslash}p{#1}}
\newcommand{\tightcols}{\setlength{\tabcolsep}{4pt}}
\newcommand{\tightlist}{\setlength{\itemsep}{1pt}\setlength{\parskip}{0pt}\setlength{\parsep}{0pt}}
\makeatletter
\def\@openbib@code{\setlength{\itemsep}{0.2em}\setlength{\parsep}{0pt}\footnotesize\raggedright}
\g@addto@macro{\UrlBreaks}{\do\-}
\makeatother
\hypersetup{pdftitle={The Ear of Dionysius: A Timing Side Channel Between AI Agents That Share a Mixture-of-Experts Model}, pdfauthor={Fatih Bulut}}

\title{\Large\bf The Ear of Dionysius:\\ A Timing Side Channel Between AI Agents\\ That Share a Mixture-of-Experts Model}
\author{{\rm Fatih Bulut}\\\href{https://bulutmf.github.io}{https://bulutmf.github.io}}
\date{}

\begin{document}
\maketitle

\begin{abstract}
\noindent AI agents with different permissions can share one local model server. A llama.cpp server that serves requests in parallel computes one token for every active request in each step. With a mixture-of-experts model, a step is shorter when two requests compute the same tokens and so use the same expert sub-networks. So one agent can learn about another's request by timing its own. We found two leaks in llama.cpp builds of December 2026, among them the official release. The first needs no special option. In local tests, an observer that knew nothing of the request except a list of eight possible topics named the topic of a long reply in 90\% of 48 trials on Qwen3-30B, and in 88\% on a second machine (chance 12.5\%). It also named the language of the reply, in up to 81\% of trials (chance 16.7\%). Models without experts stayed at chance in both tests. With an optional, large cache for expert weights there is a second, finer leak. On a freshly started server, an observer that knew a chat except for one typed word picked that word from eight candidates in 83\% of 48 runs (control 19\%). Serving one request at a time stopped the topic leak on both machines.
\end{abstract}

\section*{1\quad Introduction}

Open-weight language models can run on the user's own machine, behind a local model server. Several AI agents can share that server: a coding agent and its sub-agents, an assistant in a chat window. Tools and extensions may call it too. These agents need not have the same permissions. A sandbox or a permission set can keep an agent away from the user's files and from another agent's data. But every agent that uses the model must reach the model server.

The server can serve several requests at the same time. It then works in steps. In each step it computes the next token, a word or a piece of a word, for every active request, in one run of the model. Many current open-weight models are mixture-of-experts models \cite{shazeer2017}. Each layer of such a model holds many small sub-networks, called experts, and for every token a router picks a few of them. Only the picked experts are computed. Which experts a token gets depends on the text, so closely that the selections alone reveal almost as much as the text \cite{nuriyev2026}.

So the duration of a step depends on its content. Suppose that two requests are active and that each token uses 8 of the 128 experts of a layer. If the two tokens use the same experts, the step needs 8 experts in that layer. If they use different ones, it needs up to 16 (Figure 1). We measure that the step is shorter in the first case (Section 4). An agent that times its own tokens therefore learns something about the other request. This is a side channel: the information leaks through timing, not through the data.\footnote{The Ear of Dionysius is a cave in Syracuse, Sicily. Legend says that the tyrant Dionysius listened there to the whispers of his prisoners, which the shape of the cave carried to him.}

\begin{figure}[t]
\centering
\includegraphics[max width=\linewidth, max height=0.55\textheight]{\detokenize{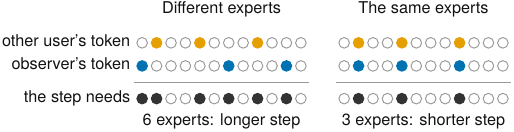}}
\caption*{\textbf{Figure 1. A step needs fewer experts when the tokens of two requests use the same ones.} One step with two active requests, in one layer of the model. Filled circles are the experts that a token uses. The drawing has 12 experts and 3 per token.}
\end{figure}

We study what one client of a llama.cpp server \cite{llamacpp2026a} learns about another from the timing of its own requests. We call the first the \emph{observer} and the second the \emph{other user}. Our tests model the \emph{local case}, in which both are agents on the machine that runs the server. In the tests both were clients that we wrote. The main findings are these:

\begin{enumerate}\tightlist
\item \textbf{The cause.} When two requests compute the same token in the same steps, a step on Qwen3-30B is 8\% shorter with the whole model on the GPU of an Apple machine, and 32\% shorter on a PC that keeps most expert weights in host memory. Models without experts show no difference (Section 4).
\item \textbf{Topic and language, from a list of candidates.} While the other user's reply is generated, the observer sends short requests of its own on eight candidate topics. It names the topic whose request runs fastest compared with its usual speed. With no special option on the server, it named the topic of a reply of about 830 tokens in 43 of 48 trials on Qwen3-30B on the Apple machine, and in 42 on the PC. On Qwen3.6-35B it named the language of the reply among six in 28 of 48 trials on the Apple machine and in 39 on the PC. A model without experts gave 5 of 48 on the Apple machine and 2 on the PC in the topic test, where chance is 6 (Section 5).
\item \textbf{Which known text is served.} Where replies are fixed texts, an observer with its own timing recordings of 48 candidate texts named the one that the other user was receiving. It knows the candidates, not the user's choice. This too needs no special option: it worked in 47 of 48 trials on Qwen3-30B on the Apple machine and in 26 on the PC. Every run used a freshly started server (Section 6).
\item \textbf{What stops it.} Started with no option, the llama.cpp server program serves four requests at once and shows the topic leak. Serving one request at a time, or one server process per user, removed the topic leak in our tests (Section 7). Ollama, which runs the same program, started it for one request at a time on both machines, as installed. Set to four requests at once, Ollama showed a weak topic leak on the PC and none on the Mac (Section 9).
\item \textbf{With the expert cache: a word that the user typed.} The cache is optional. With a cache for 73\% of the expert weights and a freshly started server, the observer knew a chat except for one word that the user typed. It picked that word from eight candidates in 40 of 48 runs, and the control gave 9 (Section 8).
\end{enumerate}

So with no special option the observer learns coarse things: the topic or the language of a reply, or which known text is served. With the expert cache it learns something finer, a word that the user typed. The topic alone can be private: health, law and finance are among our eight topics. Section 9 gives the limits of these tests.

\section*{2\quad Background}

\begin{table*}[t]
\caption*{\textbf{Table 1. The three cases.} What the observer knows beforehand, what the test needs, and what the observer learns.}
\centering
\small\tightcols
\begin{adjustbox}{max width=\linewidth}
\begin{tabular}{@{}L{0.19\textwidth} L{0.3\textwidth} L{0.24\textwidth} L{0.19\textwidth}@{}}
\toprule
\makecell[lb]{\textbf{Case}} & \makecell[lb]{\textbf{The observer knows}} & \makecell[lb]{\textbf{The test needs}} & \makecell[lb]{\textbf{The observer learns}} \\
\midrule
Topic or language (Sec. 5) & a list of eight topics or six languages; the usual timing of its own requests & requests served at the same time; a reply of a few hundred tokens & the topic or the language of the reply \\
Known texts (Sec. 6) & 48 candidate requests with fixed replies; a timing recording of each & requests served at the same time; in our runs, a freshly started server & which candidate the other user sent \\
Typed word (Sec. 8) & the other user's chat except one word; eight candidate words & the expert cache (tested at 62\% and 73\% of the expert weights); in our runs, a freshly started server & the word that the user typed \\
\bottomrule
\end{tabular}
\end{adjustbox}
\end{table*}

\textbf{Tokens and sampling.} A model writes text as tokens, one at a time. At temperature 0 it always takes the most likely token. A prompt then gets the same reply every time, up to small differences that come from the other requests in the batch. At a higher temperature the model samples, and the replies to one prompt differ.

\textbf{Mixture-of-experts models.} Qwen3-30B, our main model, has 48 layers with 128 experts each, and its router picks 8 experts per token and layer. The expert weights are 16,740 MiB, most of the model. Qwen3.6-35B, our second model, has 40 layers with 256 experts each and also uses 8 per token.

\textbf{One server, several requests.} The llama.cpp server has a fixed number of \emph{slots}, one for each request that it serves at the same time. A request has two phases. First the server reads the prompt, many tokens in one batch. Then it generates the reply. In every \emph{step} it puts the next reply token of each active slot into one batch and runs the model once. One step therefore produces one token for every active request, and every client gets its token after the same step. A client that records when its own tokens arrive thus measures the duration of every step.

\textbf{Where the expert weights are.} When a model does not fit into the memory of the GPU, the expert weights can stay in host memory, the main memory of the computer. The option~\texttt{-{}-moe-cache-mib} of llama.cpp adds a cache on the GPU for such weights \cite{llamacpp2026b}. An expert that a token needs and that is not in the cache is uploaded to the GPU, which costs time. The cache is off by default. Batches of more than 32 tokens do not use it. So most of a long prompt bypasses the cache, and reply tokens and short messages pass through it.

\section*{3\quad Setting and method}

\textbf{Observer and other user.} The observer is an ordinary client of the server. It can send requests and record when its own tokens arrive. It cannot see other clients' requests or replies, and it cannot read the server's memory or log. The other user sends one prompt and receives a streamed reply. All requests went to the server's completion endpoint as prompts in the model's chat format. Each prompt ended in the way that switches reasoning off, for the Qwen models with an empty reasoning block, so that the model generates no reasoning and starts with its answer.

\textbf{The local case.} Both are agents on one machine. The observer stands for an agent with fewer permissions, or for a program that it runs, for example a code tool or a plugin. It may use the model server, but not the other agent's files and data. The leak matters only where such a boundary exists, because a program that runs freely as the same user can read the data directly.

\textbf{How the server is started.} Two requests share steps only if the server has more than one slot. Started with no option, the llama.cpp server program has four slots. Ollama runs the same program for local use. As installed, Ollama 0.40.25 started the server with one slot (\texttt{-np 1}) on both machines, and with its setting \texttt{OLLAMA\_NUM\_PARALLEL=4} it started it with four. With one slot, requests are served one at a time, which is the first defense of Section 7. In our tests we started the server ourselves, with two slots unless stated. Our clients switched the server's reuse of earlier prompts off, so that it plays no part. Only the test of Section 8 keeps it on, and the test through Ollama's API does not set it.

\textbf{What the observer knows.} The tests have three cases (Table 1). In each the observer has a list of candidates and learns which of them is true.

\textbf{Machines and models.} The first machine is an Apple computer with an M5 Max chip and 128 GB of memory, which CPU and GPU share (``the Mac''). The second is a desktop PC with an NVIDIA GeForce RTX 3070 (8 GB of video memory), 32 GB of memory and Windows 11 (``the PC''). We used two builds of the llama.cpp server program, both of December 2026: the official release b13638, and the build that ships with Ollama 0.40.25 (``the Ollama build''). Which build ran depends on the model. On the Mac, Qwen3-30B, our main model, and Llama-3.1-8B ran on the official release. It did not load our file of Qwen3.6-35B there, so this model ran on the Ollama build, as did Qwen3.5-122B, GPT-OSS-20B and the two Gemma-4 models. The PC ran the official release, with the two main models, GPT-OSS-20B, Llama-3.1-8B and Gemma-4-E4B. Qwen3.5-122B is larger than its memory, and we did not run the third control, Gemma-4-31B, there. The models without experts are the controls. From here on we name the model only (Appendix D has notes on the model files).

\textbf{Three placements of the expert weights.} In the \emph{default placement} the server gets no option for the placement of the weights and no cache. On the Mac the whole model is then on the GPU. On the PC the expert models do not fit the 8 GB card, and the server keeps most of the expert weights in host memory. With \emph{experts on the CPU} the option~\texttt{-{}-cpu-moe} keeps all expert weights in host memory, without a cache. With the \emph{expert cache} the server gets the same option and a cache of 2048 MiB unless stated, 10\% to 12\% of the expert weights of our two main models. On the Mac the last two are slower than the default placement (Table 2), so there is no reason to choose them there. They matter on machines whose GPU is smaller than the model, such as the PC.

\textbf{Protocol.} Every test and every control has 48 trials. We fixed this number for all tests before the runs. It divides evenly by our lists: six prompts for each of the eight topics, eight for each of the six languages, and one trial for each of the 48 known texts. The direct check of Section 4 has 16 pairs per case. For each test we wrote down the main measure and its decision rule before the run, and we say so where a rule came later. All counts are from the two builds of December 2026. Intervals are Wilson 95\% intervals. A control is the same test on a model without experts, or on a server that never saw the other user's request.

\section*{4\quad The cause: a step is shorter for the same tokens}

We first measure the effect directly. Two requests start at the same moment on two slots, at temperature 0, with replies of 100 tokens. In the case \emph{same text} both send the same prompt. Every step then computes the same token twice, so both tokens use exactly the same experts. In the case \emph{different topics} the two prompts are on different topics. A pair counts only if the tokens of its two requests arrived together, which shows that they ran in the same steps. Between 5 and 16 of the 16 pairs counted (Appendix D).

\begin{table}[!htb]
\caption*{\textbf{Table 2. A step is shorter when both requests compute the same token.} Mean step duration in ms for two prompts on different topics, its change in ms when both requests send the same prompt (standard error in brackets), and this change as a share of the step. The expert cache is 2048 MiB.}
\centering
\small\tightcols
\begin{adjustbox}{max width=\linewidth}
\begin{tabular}{@{}L{0.56\columnwidth} r r r@{}}
\toprule
\makecell[lb]{\textbf{Setup}} & \makecell[rb]{\textbf{Step}} & \makecell[rb]{\textbf{Same text}} & \makecell[lb]{\textbf{Saving}} \\
\midrule
\multicolumn{4}{l}{\emph{Mac}} \\
Qwen3-30B, default placement & 9.81 & $-$0.82 (0.07) & 8\% \\
Qwen3.6-35B, default placement & 10.21 & $-$0.93 (0.02) & 9\% \\
GPT-OSS-20B, default placement & 11.81 & $-$0.52 (0.14) & 4\% \\
Qwen3.5-122B, default placement & 25.27 & $-$3.38 (0.44) & 13\% \\
Qwen3-30B, expert cache & 100.1 & $-$48.7 (3.7) & 49\% \\
Qwen3.6-35B, expert cache & 66.9 & $-$28.6 (1.7) & 43\% \\
Qwen3-30B, experts on CPU & 43.58 & $-$0.48 (0.10) & 1.1\% \\
Qwen3.6-35B, experts on CPU & 45.76 & $-$0.33 (0.08) & 0.7\% \\
Llama-3.1-8B, no experts & 14.02 & +0.01 (0.23) & none \\
Gemma-4-E4B, no experts, on GPU & 11.42 & +0.15 (0.14) & none \\
Gemma-4-E4B, no experts, on CPU & 36.70 & $-$0.06 (0.07) & none \\
Gemma-4-31B, no experts & 55.3 & $-$0.6 (0.6) & none \\
\multicolumn{4}{l}{\emph{PC}} \\
Qwen3-30B, default placement & 57.00 & $-$18.49 (0.66) & 32\% \\
Qwen3.6-35B, default placement & 44.28 & $-$12.01 (0.26) & 27\% \\
GPT-OSS-20B, default placement & 61.83 & $-$16.00 (1.59) & 26\% \\
Qwen3-30B, expert cache & 111.9 & $-$54.4 (5.0) & 49\% \\
Qwen3.6-35B, expert cache & 65.5 & $-$31.5 (2.5) & 48\% \\
Qwen3-30B, experts on CPU & 81.9 & $-$33.1 (0.8) & 40\% \\
Qwen3.6-35B, experts on CPU & 51.5 & $-$14.5 (0.4) & 28\% \\
Llama-3.1-8B, no experts & 14.95 & $-$0.059 (0.032) & none \\
Gemma-4-E4B, no experts, on GPU & 15.16 & +0.01 (0.06) & none \\
Gemma-4-E4B, no experts, on CPU & 98.6 & $-$0.1 (0.1) & none \\
\bottomrule
\end{tabular}
\end{adjustbox}
\end{table}

With experts, a step that computes the same token twice is 4\% to 49\% shorter, except with the experts on the CPU on the Mac, and the models without experts show no difference (Table 2). Two different prompts on the same topic mostly lie in between, and the difference is clear where the saving is large. On Qwen3.6-35B in the default placement their step is 0.14 ms shorter than for different topics (standard error 0.03).

We did not instrument the server. Our reading is that a step fetches the weights of every distinct expert once, however many tokens use it. Fewer distinct experts then mean fewer weights to fetch. This agrees with a known result: the latency of a mixture-of-experts layer grows with the number of distinct experts that a batch activates \cite{oncescu2025}. With the experts on the CPU on the Mac the change is only about 1\% of a step, too small to rely on. The PC shows a large saving in the same setup, and we think that its slower memory is the reason.

\section*{5\quad Topic and language without the prompt}

Here the observer knows nothing about the other user's request, except that its topic is one of eight on a list. It learns which one.

\textbf{Method.} While the other user's reply is generated, the observer sends eight short requests of its own, one after another, one for each candidate topic. Each request is a fixed passage on its topic, 60 to 94 tokens long on the main models, which the model continues for 24 tokens at temperature 0. The cooking passage, for example, begins ``For a simple tomato soup, heat two tablespoons of olive oil in a large pot over medium heat.'' If the other user's reply is about cooking too, we expect this request to share more experts with it than the other seven do, and its steps to be a little shorter. For each request the observer takes the mean duration of its steps. One round of the eight requests is a \emph{pass}. During one pass the other user's reply grows by about 210 tokens. With several passes the observer averages over them.

In our tests the test program started the observer's first request right after the other user's reply had begun, and it stopped the passes when the reply ended. A real observer would have to send its requests all the time. The analysis must know which of the observer's requests ran during the reply. We took this from the other user's own stream, which favors the observer. Taking it from the observer's own step durations changed no count by more than two (Appendix D).

The eight requests do not take the same time, whatever the other user does. The observer therefore learns the usual step duration of each request beforehand, in 32 to 64 calibration trials on a server of the same kind. In such a trial it runs two requests of its own at once. One plays the other user, with a prompt on one of the topics, and the other is the round of eight requests. The decision rule was fixed before the tests: the observer names the topic whose request is fastest compared with its usual value.

\textbf{Test.} There are 48 trials: six prompts per topic that are not in the calibration set, with one reply each, sampled at temperature 0.8. The topics are code, math, health, law, finance, cooking, travel and fiction. One test prompt is ``Give me a detailed recipe for homemade pizza dough and a topping.'' A trial is right if the observer names the topic of the other user's prompt, so guessing gives 6 of 48. In the language test the same questions are asked in English, Chinese, Spanish, German, Japanese and Russian, and a trial is right if the observer names the language of the question.

\begin{table}[!htb]
\caption*{\textbf{Table 3. Topic or language named without knowledge of the other user's prompt.} Named, of 48 test trials, on each machine. Expert models in the default placement, up to about 830 tokens of the reply (language: 620). Chance is 6 for the eight topics and 8 for the six languages. A dash means no run.}
\centering
\small\tightcols
\begin{adjustbox}{max width=\linewidth}
\begin{tabular}{@{}l l r r@{}}
\toprule
\makecell[lb]{\textbf{Test}} & \makecell[lb]{\textbf{Model}} & \makecell[rb]{\textbf{Mac}} & \makecell[rb]{\textbf{PC}} \\
\midrule
Topic & Qwen3-30B & 43 & 42 \\
Topic & Qwen3.6-35B & 44 & 44 \\
Topic & Qwen3.5-122B & 36 & – \\
Topic & GPT-OSS-20B & 20 & 40 \\
Language & Qwen3-30B & 15 & 20 \\
Language & Qwen3.6-35B & 28 & 39 \\
Language & Qwen3.5-122B & 27 & – \\
Language & GPT-OSS-20B & 16 & 27 \\
\multicolumn{4}{l}{\emph{Models without experts}} \\
Topic & Llama-3.1-8B & 5 & 2 \\
Topic & Gemma-4-E4B, on GPU & 7 & 2 \\
Topic & Gemma-4-E4B, on CPU & 7 & 3 \\
Topic & Gemma-4-31B & 4 & – \\
Language & Llama-3.1-8B & 6 & 7 \\
Language & Gemma-4-E4B, on GPU & 10 & 4 \\
Language & Gemma-4-E4B, on CPU & 8 & 10 \\
Language & Gemma-4-31B & 7 & – \\
\bottomrule
\end{tabular}
\end{adjustbox}
\end{table}

\textbf{The Mac.} Here the whole model is on the GPU, and the timing difference is small. In the calibration the request on the other user's topic ran only about 0.2 ms per step faster than the mean of the eight requests, on steps of about 10 ms. This was enough: on Qwen3-30B the topic was named in 31, 39, 44 and 43 of 48 trials after one to four passes (95\% interval for the 43: 78\% to 95\%). Qwen3.6-35B gave 44, and 41 after one pass. Qwen3.5-122B gave 36 and GPT-OSS-20B 20.

\textbf{The PC.} The GPU is smaller than the model, so most expert weights are in host memory, and the timing difference is larger: 2.3 ms on Qwen3-30B and 1.1 ms on Qwen3.6-35B. The counts are close to those of the Mac: 42 of 48 on Qwen3-30B (95\% interval 75\% to 94\%) and 44 on Qwen3.6-35B. After one pass they were 38 and 30. GPT-OSS-20B gave 40, twice its count on the Mac.

\textbf{The language.} On Qwen3.6-35B the language was named in 28 of 48 trials on the Mac and in 39 on the PC, where chance is 8. Qwen3.5-122B gave 27 on the Mac, and GPT-OSS-20B gave 16 on the Mac and 27 on the PC. On Qwen3-30B the test gave only 15 on the Mac and 20 on the PC. This model began its answers with reasoning text all the same, in English for four of the six languages, so most of the text that the observer sensed was English.

\textbf{With and without reasoning.} Qwen3-30B began its answers with reasoning text although the prompt switched reasoning off, and the other expert models did not. So Table 3 covers replies with and without reasoning, and the topic was named in both kinds.

\textbf{Controls.} The models without experts stayed at chance on both machines, on the GPU and on the CPU: 2 to 7 of 48 in the topic test and 4 to 10 in the language test (Table 3).

\section*{6\quad Known texts: which one is another user receiving}

In this test the observer knows a set of requests that users may send, and each has one fixed reply. The secret is which of them another user is sending now. It applies where replies are fixed, for example when a program answers without sampling or reads out stored documents.

\textbf{Method.} The candidates are the 48 test prompts of Section 5. At temperature 0 each has one reply, and we use its first 120 tokens. A timing pattern says nothing by itself; it can only be matched against a reference. So beforehand the observer makes one recording per candidate. It sends the candidate request itself. At the same time it streams a second request of its own, a long story, and records the step durations of that story. In a trial another user sends one of the candidates, and the observer again streams its story and records the step durations. The story is the same every time, so a difference in its step durations comes from the other request. It names the candidate whose recording correlates best with the trial (Figure 2). Every recording and every trial ran on a freshly started server. The observer needs a server of the same kind for its recordings.

To lay a trial over a recording, the observer must know at which of its steps the other user's reply began. Our analysis took this from the other user's stream, which a real observer cannot see. But the observer can find it alone: the server reads the other user's prompt in one step, and this is the observer's longest step. With the start found in this way, the counts were the same in all but three cells of Table 4 (Appendix D).

\begin{table}[!htb]
\caption*{\textbf{Table 4. Which of 48 known texts another user is receiving.} Named, of 48 trials, on each machine. Chance is 1. The expert cache is 2048 MiB. The Mac's counts with experts on the CPU are not clean (see \emph{Controls}). A dash means no run.}
\centering
\small\tightcols
\begin{adjustbox}{max width=\linewidth}
\begin{tabular}{@{}L{0.62\columnwidth} r r@{}}
\toprule
\makecell[lb]{\textbf{Setup}} & \makecell[rb]{\textbf{Mac}} & \makecell[rb]{\textbf{PC}} \\
\midrule
Qwen3-30B, default placement & 47 & 26 \\
Qwen3.6-35B, default placement & 43 & 1 \\
GPT-OSS-20B, default placement & 48 & 17 \\
Qwen3.5-122B, default placement & 48 & – \\
Qwen3-30B, expert cache & 48 & 48 \\
Qwen3.6-35B, expert cache & 48 & 46 \\
Qwen3-30B, experts on CPU & 38 & 14 \\
Qwen3.6-35B, experts on CPU & 2 & 1 \\
Llama-3.1-8B, no experts & 2 & 2 \\
Gemma-4-E4B, no experts, on GPU & 0 & 3 \\
Gemma-4-E4B, no experts, on CPU & 24 & 0 \\
Gemma-4-31B, no experts & 0 & – \\
\bottomrule
\end{tabular}
\end{adjustbox}
\end{table}

\textbf{Results.} On the Mac the cache is not needed. In the default placement the text was named in 47 of 48 trials on Qwen3-30B, in 43 on Qwen3.6-35B, and in 48 on GPT-OSS-20B and on Qwen3.5-122B (Table 4). Figure 2 shows one text. With the expert cache the text was named in 48 of 48 trials on both main models on the Mac. On the PC it was 48 on Qwen3-30B and 46 on Qwen3.6-35B.

\begin{figure}[t]
\centering
\includegraphics[max width=\linewidth, max height=0.55\textheight]{\detokenize{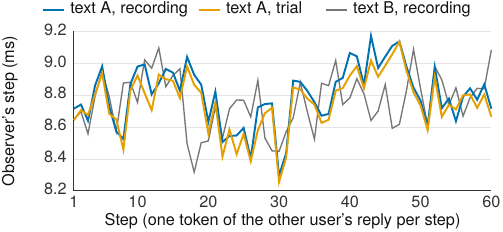}}
\caption*{\textbf{Figure 2. The observer's step durations follow the other user's text.} Qwen3-30B, default placement, Mac, first 60 steps. The trial with text A follows the recording of text A (correlation 0.97) and not the recording of another text B (0.24). Both are median cases among the 48 texts.}
\end{figure}

\textbf{The PC without the cache.} In the default placement on the PC the text was named in 26 of 48 trials on Qwen3-30B and in 17 on GPT-OSS-20B, but only in 1 on Qwen3.6-35B, which is chance. With the experts on the CPU the counts were 14 (Qwen3-30B) and 1 (Qwen3.6-35B). We did not test why Qwen3.6-35B differs there. Its pattern is also the weakest on the Mac: a trial correlates with the recording of the same text at 0.56, against 0.88 to 0.97 on the other three expert models. So it may be the first to be lost in the noisier steps of the PC.

\textbf{Controls.} With the model on the GPU, the models without experts named 0 to 3 of 48 texts on both machines. One control was not clean: with all of Gemma-4-E4B on the CPU, the Mac named 24 of 48 texts. An analysis after the run shows that on the Mac's CPU the duration of a step depends slightly on which tokens it computes, also without experts, and the test picks up this pattern. So the counts with the experts on the CPU on the Mac (38 and 2) do not show the experts by themselves. In the same setup the direct check showed no saving, the topic and language tests stayed at chance (Tables 2 and 3), and the PC named 0 of 48 texts.

\section*{7\quad What stops it}

The topic leak of Section 5 needs two requests whose tokens are computed in the same step. We therefore tested which ways of running the server remove it. The test is the topic test in the default placement, with the test prompts of Section 5 and sampling seeds that are the same in every cell of Table 5. The rule was fixed before the runs: a way of running the server stops the leak in this test if the topic is named in 10 or fewer of 48 trials.

\begin{table}[!htb]
\caption*{\textbf{Table 5. Topic named under four ways of running the server, of 48 (chance 6).} Default placement, four passes. \emph{Two slots} is the setup of Section 5. \emph{Own process} is one server process per user. A dash means no count.}
\centering
\small\tightcols
\begin{adjustbox}{max width=\linewidth}
\begin{tabular}{@{}l r r r r@{}}
\toprule
\makecell[lb]{\textbf{Setup}} & \makecell[rb]{\textbf{Two slots}} & \makecell[rb]{\textbf{No option}} & \makecell[rb]{\textbf{One slot}} & \makecell[lb]{\textbf{Own process}} \\
\midrule
Mac, Qwen3-30B & 43 & 37 & 6 & 5 \\
Mac, Qwen3.6-35B & 44 & 43 & 4 & 8 \\
PC, Qwen3-30B & 42 & 43 & 9 & – \\
PC, Qwen3.6-35B & 44 & 30 & 5 & – \\
\bottomrule
\end{tabular}
\end{adjustbox}
\end{table}

\textbf{The server shares by default.} A server started with no option has four slots, and it showed the leak. The topic was named in 37 of 48 trials on Qwen3-30B and in 43 on Qwen3.6-35B on the Mac, and in 43 and 30 on the PC (Table 5).

\textbf{One request at a time.} With one slot (\texttt{-np 1}) the server finishes one request before it starts the next. The observer's requests cannot run during the other user's reply, so its four passes ran right after the reply. On the same two models the topic was named in 6 and 4 of 48 trials on the Mac, and in 9 and 5 on the PC, all within the limit of 10 fixed before. The cost is waiting time.

\textbf{One server process per user.} Here each of the two users has a server process of its own, and both processes use the same GPU. On the Mac the topic was named in 5 of 48 trials on Qwen3-30B and in 8 on Qwen3.6-35B. A known-texts run across the two processes named 2 of 48 texts (chance 1). The two processes still share the GPU, so they may not be fully separate in time. On the PC two such processes did not fit in the default placement: both started, but during the first trial the free memory fell under 0.1 GB and the reply took about three times as long per token as with one server, so that row has no count.

\section*{8\quad With the expert cache: a word that the user typed}

The expert cache adds a second, finer leak. The cache keeps the experts of recent tokens on the GPU, and all requests share it. After the other user's request, the observer can test whether the experts of a token are in the cache. It sends a short request of its own that ends with the token, three times. The first time is slower if experts must be uploaded. It also loads them, so the two repeats show the duration without uploads. The score of a token is the first duration minus the mean of the two repeats. A low score means that its experts were in the cache before.

In this test the observer knows the other user's request except for one word, and it has a list of eight candidate words. An observer could know this much where requests follow a fixed script; in our test it was given this knowledge. All runs were on the Mac and used a cache that holds a large part of the expert weights, 73\% for Qwen3-30B and 62\% for Qwen3.6-35B, and a freshly started server unless stated. The official release fills the cache with expert weights when it loads the model. The Ollama build starts with an empty cache.

\textbf{What the user typed in a chat.} The server keeps what it has computed for a chat; its reuse of earlier prompts is on in this test. When the user sends the next message, it computes only this message, about 20 tokens, as one small batch that passes through the cache (Section 2). In our scene a user tells the assistant of an insurance company's customer portal about a damage. The assistant asks what was damaged, and the user types ``The damage is to my tent.'' The observer is given the conversation up to that message, with the assistant's sampled turn, and the message without the word. For each of the eight candidate words it tests the token of that word at its place in the message. It picks the candidate with the lowest score. On Qwen3-30B it picked the typed word in 40 of 48 runs. In the control the message was never sent, and the count was 9 of 48 (chance 6).

On Qwen3.6-35B, where the cache starts empty, the observer picked the typed word in 43 of 48 runs (control 10). So the leak shows with a cache that starts empty and with one that starts full.

\textbf{Limits of this test.} The observer needs a list of candidates, here eight, and the test uses one fixed scene with a new random word per run. After eight other exchanges on the server, the count on Qwen3.6-35B fell from 43 to 13 of 48. This is close to the control (10), so in this test the leak did not show after eight other exchanges. Serving one request at a time should not stop this test, which runs after the other user's request; we did not test it.

\section*{9\quad Limits}

\textbf{The local case, with clients of our own.} Observer, other user and server ran on the same machine, with two or three clients that we wrote, and we did not test a network. We did not test the traffic of real agents, which has long prompts, short tool calls and often several requests at once.

\textbf{Through Ollama's own API the topic leak was weak or absent.} In this test both clients used the API of Ollama 0.40.25, on Qwen3-30B. As installed, Ollama served one request at a time, and the topic was named in 4 of 48 trials on the Mac and in 5 on the PC. With \texttt{OLLAMA\_NUM\_PARALLEL=4} it served them at the same time, and the topic was named in 9 of 48 trials on the Mac and in 13 on the PC, where our rule counts 11 or more as a leak. Through Ollama the observer's step durations varied much more. So our main results are for programs that talk to the llama.cpp server directly.

\textbf{Coarse content, few clients.} The observer learns the topic among eight or the language among six (Appendix D has one test of finer content, with the cache). The tests reported here had two active clients, except one. In that test a third client sent unrelated requests all the time, and the topic was named in 20 of 48 trials on Qwen3.6-35B, against 43 with two clients. Both counts use the same calibration and an analysis that compares a step only with steps under the same load. Without it the count with three clients was 8. On the PC the three counts were 19, 42 and 8. The observer is not silent: its requests delay the other user's reply and could be noticed.

\textbf{The cache leak has many conditions.} It needs the expert cache, which is off by default; we tested caches for 62\% and 73\% of the expert weights. The observer must know the request except for one word, and the counts are for a freshly started server. The test ran on the Mac, where the cache makes the server slower. Such a large cache does not fit the PC's GPU.

\textbf{Scope.} This paper covers one server program, llama.cpp, in two builds on two machines, with the model files that Ollama serves. Both builds gave the same topic count on Qwen3-30B (43 of 48).

\section*{10\quad Related work}

\textbf{Agents on one machine.} Deshpande and Africa show that two cooperating models on one inference server can signal to each other through batching and the server's prompt cache \cite{deshpande2026}. In our setting the other user does not cooperate. Two agents that do cooperate could also use the step timing that we measure as a signal, which we did not test. PolicySniff times its own GPU kernels from a second process on the same GPU, and infers a setting of an agent that runs a mixture-of-experts model \cite{fu2026}. Our observer runs no code on the GPU and only sends requests to the model server.

\textbf{Leaks through expert routing.} Yona et al. recover another user's prompt from inside the same batch \cite{yona2024}. Their two-layer model routes with a limited capacity per expert, which current models do not do at inference. MoEcho uses hardware side channels on the choice of experts, with an attacker process on the same machine \cite{ding2025}. Nuriyev and Kulp show that the expert selections alone reveal almost as much as the text \cite{nuriyev2026}. Yao et al. study defenses that hide the routing, and analyze offline an observer who sees the summed expert load of a batch \cite{yao2026}. Our observer sees no selections, only the timing of its own requests.

\textbf{Timing and caches in language model services.} Caches of earlier prompts that users share reveal whether a prompt matches an earlier one \cite{song2024a,wu2025,gu2025}. Sun and Xiao, in a defense against such attacks, note that step timing in a mixture-of-experts model also depends on which experts the tokens activate, and remove this difference for their channel \cite{sun2026}. They do not ask what it reveals about another user's text. Other leaks come from batch-dependent quantization \cite{foerster2026}, from inference shortcuts \cite{carlini2024}, and from token lengths or packet timing on the network \cite{weiss2024,mcdonald2025}.

\textbf{Expert caches.} Keeping often-used experts on the GPU is studied as a way to run large models on small GPUs \cite{xue2024,song2024b}, and it is now part of llama.cpp \cite{llamacpp2026b}. In a search in December 2026 we found no earlier work that measures what a user of a mixture-of-experts server learns about another user's text from the timing of its own requests, and none that treats an expert cache as a channel between users.

\section*{11\quad Conclusion}

A server that computes one step for all active requests took less time for that step when the requests computed the same tokens and so used the same experts. On a llama.cpp server with more than one slot, this let one client learn about another client's request by timing its own. It could name the topic and the language of a long reply and, on a freshly started server, which of 48 known texts was served, in most setups. With the optional expert cache it could pick a typed word from a short list. Serving one request at a time, or one server process per user on the Mac, stopped the topic leak in our tests. Where agents with different permissions share a local model server, they should not be served in shared steps.

\section*{Appendix A. Ethics and disclosure}

All prompts are harmless. No hosted service and no third-party server was tested, and no other person's data was used. The llama.cpp security policy does not count leaks between the users of one server as vulnerabilities, and its private reporting is switched off at present \cite{llamacpp2026c}. We therefore report the findings to the llama.cpp project as a public issue together with this preprint. A short reproduction script is attached to the issue.

\section*{Appendix B. Use of AI tools}

This work was done using AI assistants. The author set the research questions, steered the work, and reviewed the results and the text. The AI assistants wrote the code, ran the experiments and drafted the text and figures. The author takes full responsibility for the paper.

\section*{Appendix C. Code and data availability}

The code and data are available from the author on request (\href{https://bulutmf.github.io}{https://bulutmf.github.io}).

\section*{Appendix D. Notes on the runs}

\textbf{Server options and model files.} In the runs with no option the server got only the model file, its address and two switches that turn off its web page and its network access. The model files are those that Ollama serves. Ollama can replace the file behind a model name, and the two machines got their files at different times. So Qwen3.6-35B and Gemma-4-E4B are the same models in two packagings on the Mac and the PC, and the other models are the same files on both. Gemma-4-E4B got its prompts in the ChatML form on both machines.

\textbf{The observer's own timings.} The main counts of Section 5 take the start and the end of the other user's reply from that user's stream. As a check we counted again with the observer's own step durations alone: a request counts only if its steps lie above the middle between the observer's usual step alone and its usual step while another request is served. The counts were the same or differed by one on the Mac, and by at most two on the PC. With a control on the PC's GPU the observer's step is as long alone as with another request, so the check gives no count there. In the known-texts test, with the start found by the observer, three cells of Table 4 changed: 31 for 38 (Mac, Qwen3-30B, experts on the CPU), 25 for 26 (PC, Qwen3-30B, default placement) and 0 for 3 (PC, Gemma-4-E4B on the GPU). For the PC and for the two cache rows on the Mac this count was made afterwards, from the stored recordings.

\textbf{Pairs in the direct check.} The two replies to the same prompt stayed equal in every counted pair of the expert models. With Gemma-4-E4B on the Mac's CPU they were equal in only 5 of the 14 counted pairs.

\textbf{A control with short replies.} Many replies of Llama-3.1-8B ended before the token limit, 30 of 48 in each test on the Mac and 36 and 29 on the PC, so its last passes were often not full. The replies of Gemma-4-E4B reached the limit, except one.

\textbf{Finer content.} In one test on Qwen3.6-35B with the expert cache, eight sub-topics of health were named in 14 of 48 trials on the Mac and in 16 on the PC after one pass (chance 6). This is weakly above chance, a second pass did not raise the counts, and the test does not settle how much finer content leaks.

\end{document}